\documentclass{article}

\PassOptionsToPackage{numbers,square}{natbib}
\usepackage[final,sglblindworkshop]{neurips_2026}
\workshoptitle{Foundation Models for Temporal Systems: From Forecasting to World Modeling}

\usepackage[utf8]{inputenc}
\usepackage[T1]{fontenc}
\usepackage{xurl}
\usepackage{booktabs}
\usepackage{amsfonts}
\usepackage{amsmath}
\usepackage{amssymb}
\usepackage{graphicx}
\usepackage{microtype}
\usepackage{xcolor}
\usepackage{float}
\usepackage{needspace}
\usepackage{hyperref}
\hypersetup{hidelinks,
  pdftitle={The Reliability Horizon: A Temporal Stress Test for Forecast Recalibration},
  pdfauthor={Adarsh Agrawal},
  pdfsubject={arXiv extended author version; accepted at NeurIPS 2026 FMTS workshop}}

\newcommand{\drel}{\Delta_{\mathrm{rel}}}
\newcommand{\dlog}{\Delta_{\log}}

\newcommand{\ci}[2]{[#1,#2]}
\title{The Reliability Horizon: A Temporal Stress Test for Forecast Recalibration%
\thanks{Accepted at the NeurIPS 2026 FMTS workshop
\citep{agrawal2026horizon}. Extended author version.}}
\author{Adarsh Agrawal\\Stony Brook University}

\begin{document}
\raggedbottom
\nocite{
  le2026crowd,
  indukuri2026grounded,
  karger2025forecastbench,
  nova2025two,
  ghosh2026finbench,
  agrawal2026incident,
  niculescu2005predicting,
  vidgen2024mlcommons,
  ye2026forecastdojo,
  agrawal2026paretoproof,
  gneiting2007scoring,
  agrawal2026schema,
  paleka2025pitfalls,
  nova2025premier,
  agrawal2026scores,
  rahman2026deployment,
  agrawal2026proofdebt,
  holm1979simple,
  babu2026selfhealing,
  agrawal2026actionproof,
  kumar2019verified,
  feng2026dddas,
  dai2026bbc,
  vidgen2024mlcommons_other,
  chi2026worldreasoner,
  agrawal2026authority,
  lakens2017equivalence,
  nova2025sonic,
  agrawal2026counterexamples,
  liu2026chain,
  agrawal2026textjudges,
  cheng2026polybench,
  agrawal2026correctness,
  efron1987bootstrap,
  agrawal2026coherence,
  kurki2025precipitation,
  agrawal2026procedure,
  roelofs2022mitigating,
  nova2024family,
  nechepurenko2026foresight,
  agrawal2026temporalvalidity,
  lu2025superforecasters,
  agrawal2026turbogrpo,
  soni2026viability,
  agrawal2026threeverifiers,
  nel2025kalshibench,
  nova2025embeddings,
  kull2017beta,
  agrawal2022debiasgan,
  murphy2025metocean,
  vidgen2024construct,
  agrawal2018arima,
  zeng2025futurex,
  agrawal2026horizon,
  vidgen2024mlcommons_url%
}

\maketitle

\begin{abstract}
Recalibration that helps retrospectively can fail once deployed. We introduce the
\emph{reliability horizon}, a deployment protocol that requires a calibration gain
to survive three checks: a balanced audit across lead times, utility guardrails,
and independent temporal validation. On $1{,}481$ resolved Polymarket markets,
including $633$ observed at every horizon, calibration shows no detected degradation
from one day to six months. Metaculus shows the same pattern. Kalshi degrades sharply
with horizon, and the protocol returns \textsc{recalibrate}, with the gain persisting
on later events. For nine language-model forecasters, small retrospective ensemble
gains fail multiplicity correction and are not confirmed on $111$ later events or
$312$ frozen prospective outcomes. The protocol blocks deployment. Smoother Platt
and beta maps reduce log-score penalties but do not change this decision.
Synthetic controls detect injected defects in $91.7\%$ of runs at the prospective
sample size, and power analysis quantifies the effects that remain unresolved.
The protocol recalibrates persistent defects that pass temporal and utility checks
and leaves forecasts alone when those checks do not establish a benefit.
\end{abstract}

\section{Introduction}

A recalibration map that improves calibration on historical data is not, by itself,
a reason to deploy it. Calibration varies with domain and lead time
\citep{le2026crowd}, dynamic benchmarks require timestamp-valid evaluation
\citep{karger2025forecastbench,paleka2025pitfalls,cheng2026polybench}, and a map that
improves calibration can still worsen a proper score or fail under temporal shift
\citep{gneiting2007scoring,rahman2026deployment}. Practitioners need a rule that
answers a deployment question, not only an estimation question.

We separate three claims that are often merged:
\begin{enumerate}
\item \textbf{Trend:} does calibration change with lead time?
\item \textbf{Equivalence:} is any change practically negligible?
\item \textbf{Benefit:} does a fitted correction improve forecasts on future events
without harming utility?
\end{enumerate}
These claims require different evidence. Markets visible six months before resolution
are a selected subset of those visible one day before resolution. Holding event
identity fixed controls that composition change; it does not automatically make
horizon differences negligible or justify a correction. Deployment additionally
requires an out-of-sample gain that persists through time. Recent time-gated
financial evaluation \citep{ghosh2026finbench} and replayable forecasting
environments \citep{ye2026forecastdojo} strengthen the case for testing that
last step explicitly.

\Needspace{5\baselineskip}
\paragraph{Contributions.}
\begin{itemize}
\item \textbf{A deployment protocol.} Cross-fitted screening, Holm-controlled
multiplicity, log-score and decision-loss guardrails, and independent temporal
validation produce explicit \textsc{recalibrate}, \textsc{skip}, or \textsc{reject}
decisions.
\item \textbf{A balanced-panel audit.} The same $633$ markets are compared at five
horizons, removing changing market composition from the within-panel comparison.
\item \textbf{Validation in both directions.} Kalshi and a synthetic distortion
demonstrate detection of persistent miscalibration. Language-model ensembles show
why positive retrospective intervals are insufficient grounds for deployment.
\item \textbf{A frozen prospective registry.} Predictions for $390$ markets are
locked before resolution, with maturity checks and bounds for pending outcomes.
\end{itemize}

\subsection{Related work}

\paragraph{Calibration of crowds and models.}
Prediction-market calibration varies by domain and horizon \citep{le2026crowd}.
ForecastBench, leakage-focused evaluation, and live prediction-market benchmarks
make temporal validity central to language-model forecasting
\citep{karger2025forecastbench,paleka2025pitfalls,cheng2026polybench}.
FutureX and Foresight Arena extend live evaluation
\citep{zeng2025futurex,nechepurenko2026foresight}, while Forecast-Dojo reconstructs
dated evidence trajectories for replay \citep{ye2026forecastdojo}.
WorldReasoner evaluates reasoning validity \citep{chi2026worldreasoner};
a martingale audit instead examines coherence along the probability path
\citep{agrawal2026coherence}. These address complementary questions to whether
a fitted correction earns deployment.

\paragraph{Recalibration methods.}
Isotonic, Platt, and beta calibration fit corrections to probability estimates
\citep{niculescu2005predicting,kull2017beta}. Calibration-error estimators address
the uncertainty in measuring those estimates
\citep{kumar2019verified,roelofs2022mitigating}.
We compare correctors on the same cross-fitted ensemble forecasts and evaluate
both reliability and scoring utility. The 2026 Beta-Bernoulli Calibrator learns
from outcomes and human forecasts to represent uncertainty over event likelihood
\citep{dai2026bbc}; it is distinct from the classical beta map evaluated here.
CHAIN changes evidence weighting, aggregation, and fusion inside forecasting
\citep{liu2026chain}, rather than only remapping completed forecasts.

\paragraph{Deployment under shift.}
Proper scoring rules measure forecast quality beyond binned calibration
\citep{gneiting2007scoring}; temporal-shift analysis and equivalence testing
address persistence and practical tolerance
\citep{rahman2026deployment,lakens2017equivalence}.
Our focus is the go-or-no-go decision for a fitted correction: estimation,
utility, and independent time checks form one deployment protocol.
Operational studies of time-series foundation models likewise emphasize
regime-specific deployment rather than a universal best forecaster
\citep{soni2026viability}. Our gate concerns the correction, not selection of
the underlying forecasting model.

\paragraph{Auditing a proposed intervention.}
Benchmark construction separates the capability being measured from the machinery
used to measure it \citep{vidgen2024construct,vidgen2024mlcommons}.
Adjacent audits distinguish a score's decision authority from its downstream value
\citep{agrawal2026scores,agrawal2026authority}, and a correct proof's local
objectives from its later maintenance outcome \citep{agrawal2026paretoproof}.
Here, the corresponding distinction is between historical calibration improvement
and temporally validated forecast utility.

\section{Setup and temporal validity}
\label{sec:inputs}

\paragraph{Data.}
The crowd audit covers $1{,}481$ resolved Polymarket markets with at least
$\$100$k volume. The balanced subset contains $633$ markets observed at $1$d,
$1$w, $1$m, $3$m, and $6$m before resolution. The model analysis retains $318$
markets after dated-input screening; a later-event holdout contains $111$ events.
A separate frozen prospective registry contains $390$ markets, of which $312$
have resolved at the analysis. Metaculus ($389$ markets) and Kalshi ($183$) provide
venue-level comparisons, not extra model-training data.
Table~\ref{tab:flow} distinguishes markets from repeated forecast rows.

\begin{table}[!ht]
\caption{Analysis flow. Markets and repeated forecast rows are distinct units.}
\label{tab:flow}
\centering
\small
\begin{tabular}{lrrl}
\toprule
Analysis & Markets & Repeated rows & Note\\
\midrule
Polymarket crowd, full & $1{,}481$ & -- & $\geq\$100$k volume\\
Polymarket crowd, balanced & $633$ & $3{,}165$ & five horizons\\
Model retrospective, valid & $318$ & $13{,}050$ & $1{,}450$ market-horizons\\
Later-event holdout & $111$ & -- & independent later events\\
Frozen prospective & $390$ & $312$ resolved & predictions frozen\\
\bottomrule
\end{tabular}
\end{table}

\paragraph{Panel composition.}
The balanced panel fixes event identity across horizons and represents $42.7\%$ of
the full sample. It favors longer-lived, more liquid markets
(Table~\ref{tab:selection}). Excluded markets show similar near-term ECE
(Appendix~\ref{sec:crowd}); they remain relevant to generalization beyond the panel.

\begin{table}[H]
\caption{Balanced versus excluded Polymarket markets. The balanced panel comprises
$42.7\%$ of the full sample.}
\label{tab:selection}
\centering
\small
\begin{tabular}{lrr}
\toprule
Property & Balanced ($633$) & Excluded ($848$)\\
\midrule
Mean resolution probability & $0.61$ & $0.58$\\
Median volume & $\$487$k & $\$218$k\\
Politics & $31\%$ & $28\%$\\
Crypto/finance & $24\%$ & $33\%$\\
Sports & $18\%$ & $19\%$\\
Other & $27\%$ & $20\%$\\
\bottomrule
\end{tabular}
\end{table}

\paragraph{Model information.}

Models receive the market question, background context from a snapshot of news and
reference documents dated no later than $t_{e,h}$, and a structured forecasting
prompt. They receive neither market prices nor crowd forecasts, and prediction-market
data are not part of the retrieval input.
Retrospective events resolve in January--June 2026; prospective events resolve in
June--September 2026.
The panel includes the Nova model lineage described in its family and model
reports \citep{nova2024family,nova2025two,nova2025premier}.

\begin{table}[H]
\caption{Training cutoffs recorded for the evaluated model snapshots.}
\label{tab:cutoffs}
\centering
\small
\begin{tabular}{lll}
\toprule
Model & Tier & Training cutoff\\
\midrule
GPT-5.6 Luna & Efficient & April 2026\\
Claude Haiku 4.5 & Efficient & March 2026\\
Nova 2 Lite & Efficient & February 2026\\
GPT-5.6 Terra & Balanced & April 2026\\
Claude Sonnet 5 & Balanced & March 2026\\
Nova Premier & Balanced & February 2026\\
GPT-5.6 Sol & Flagship & April 2026\\
Claude Opus 5 & Flagship & March 2026\\
gpt-oss-120b & Flagship/anchor & January 2026\\
\bottomrule
\end{tabular}
\end{table}

Across snapshots, $18$--$38\%$ of retrospective events resolve after the recorded
training cutoff. Every prospective event resolves after every cutoff, and its
prediction is frozen before resolution. These checks exclude future retrieval
documents and post-resolution querying, respectively. A training cutoff before
resolution need not precede a historical forecast timestamp; frozen predictions
provide the independent temporal test.
Dated context is an input constraint, not a substitute for outcome validation.
Related grounding and retrieval systems also treat context selection as a
separate engineering layer \citep{indukuri2026grounded,agrawal2026schema}.

\section{Method}

\paragraph{Forecasts and estimands.}
For event $e$ resolving at $t_e$ and horizon $h$, the forecast time is $t_{e,h}=t_e-h$.
The crowd comparison uses $\mathcal{E}_{\mathrm{bal}}=\cap_h\mathcal{E}_h$.
For a tier $T$, we first average probabilities,
$\bar p_{e,h}=|T|^{-1}\sum_{m\in T}p_{m,e,h}$, then fit and score a recalibrator on
that ensemble. We do not average model-level metrics. With ten equal-width bins,
\[
\mathrm{ECE}=\sum_b\frac{n_b}{n}|\bar p_b-\bar y_b|,
\qquad
\mathrm{Rel}=\sum_b\frac{n_b}{n}(\bar p_b-\bar y_b)^2.
\]
\begin{center}
\fbox{\parbox{0.94\linewidth}{\small
\textbf{Key quantities.} ECE measures average absolute calibration error;
reliability is its binned squared-error counterpart. For a fitted map $g$,
$\drel=\mathrm{Rel}(p)-\mathrm{Rel}(g(p))$ and
$\dlog=\mathrm{NLL}(p)-\mathrm{NLL}(g(p))$, so positive values favor recalibration.
NLL is mean negative log-likelihood in nats. Cross-fitting fits the map on training
folds and scores held-out folds. Equivalence tests ask whether an effect lies
within a chosen tolerance, rather than whether it differs from zero.}}
\end{center}

\paragraph{Fitting and inference.}
Five-fold cross-fitting evaluates isotonic, Platt, and beta recalibration, with
probabilities clipped to $\ci{0.001}{0.999}$. Each of $2{,}000$ bootstrap draws
resamples complete markets, preserving horizons and model membership, reconstructs
the ensemble, and refits the cross-fitted map. Reliability CIs are percentile
$95\%$ intervals; ECE equivalence uses $90\%$ intervals, with BCa sensitivity
\citep{efron1987bootstrap}. Frozen prospective maps are fitted once on $318$
retrospective markets and applied without refitting. Section~\ref{sec:inference}
specifies the tests, family correction, and metric signs.

\paragraph{Deployment rule.}
Reliability comes first. The three model tiers use a Holm-controlled screen
\citep{holm1979simple}; single-forecast controls require a positive $95\%$
reliability interval. A gain proceeds to the utility gates only after passing this
screen. Passing log-score and decision-loss noninferiority produces
\textsc{candidate}; independent temporal confirmation produces \textsc{recalibrate}.
Historical model experiments also require frozen prospective confirmation.
Table~\ref{tab:protocol} fixes decision precedence at every stage.

\begin{table}[!ht]
\caption{Deployment protocol. A positive pointwise interval cannot bypass the
familywise screen. \textsc{Candidate} is an intermediate state, not approval.}
\label{tab:protocol}
\centering
\small
\begin{tabular}{p{.15\linewidth}p{.47\linewidth}p{.27\linewidth}}
\toprule
Stage & Requirement & Outcome\\
\midrule
Screen & Holm-controlled reliability gain across model tiers;
positive $95\%$ CI for a single control & Pass: utility gates;
fail: \textsc{skip}\\
\addlinespace
Utility & $90\%$ lower bounds above $-0.08$ nats for log score
and $-0.02$ for decision loss & Pass: \textsc{candidate};\newline
fail: \textsc{reject}\\
\addlinespace
Temporal & Gain and utility re-established on independent later events;
frozen confirmation for model forecasts & Pass: \textsc{recalibrate}\\
\addlinespace
Precedence & Unresolved reliability at any evaluation & \textsc{skip}\\
\addlinespace
Precedence & Established gain but utility gate fails & \textsc{reject}\\
\bottomrule
\end{tabular}
\end{table}

\paragraph{Practical tolerances.}
We use $\pm0.02$ ECE, $0.08$ nats of log-score loss, and $0.02$ mean weighted-loss
units under $2\mathrm{FN}+\mathrm{FP}$ with threshold $1/3$. These are interpretable
operational tolerances, not universal noise floors. Margin sensitivity and the
near-calibrated $1$d regime are discussed in Section~\ref{sec:inference}.
FinBench similarly connects uncertainty assessment to decision-relevant proper
scores \citep{ghosh2026finbench}; we additionally require an independently
validated gain before approving a correction.

\subsection{Inference and decision precedence}
\label{sec:inference}

\paragraph{Ensemble estimand and bootstrap.}
Within each tier, probabilities are averaged for each market-horizon cell before
recalibration. Each draw resamples complete markets with all available horizons and
models, reconstructs the ensemble, refits the map by five-fold cross-fitting, and
scores the held-out predictions. The $95\%$ reliability interval is the
2.5th--97.5th percentile of $2{,}000$ replicates. Prospective evaluation applies a
fixed map; its bootstrap does not fit a new prospective calibrator.
The pool begins with $354$ markets and retains $318$ after input-date screening;
no missing forecast is imputed. The short-versus-long repeated-measures test uses
market as the repeated unit, with $F(1,316)=5.42$.

Reliability is nonlinear in averaged probabilities because bin membership and squared
errors change after aggregation. Near agreement between pooled and average
individual point estimates is therefore not an identity. The efficient ensemble CI
$\ci{+0.0001}{+0.0148}$ differs from the mean of individual CI endpoints,
approximately $\ci{-0.0007}{+0.0154}$. Leave-one-out checks reconstruct both the
ensemble and its recalibration map.

\paragraph{Multiplicity and decision precedence.}
The three primary reliability tests form one Holm family, with adjusted values
$\widetilde p_{(i)}=\min\{1,\max_{j\leq i}(3-j+1)p_{(j)}\}$.
Pointwise CIs estimate effect uncertainty; they are not simultaneous intervals
and cannot override the familywise screen. Downstream checks test stability
but cannot promote a tier that fails the primary screen.

On an independent validation set, an unresolved reliability interval returns
\textsc{skip}. Only an established gain proceeds to utility, where failure to
establish noninferiority returns \textsc{reject}. This is a deployment decision,
not a claim that harm exceeds the tolerance. Exploratory model-by-horizon analyses
use Benjamini--Hochberg control.

\paragraph{Bootstrap tails and equivalence.}
The efficient log-score tail fraction is
\[
q_{\log}=\frac{1}{2000}\sum_{r=1}^{2000}\mathbf{1}\{\dlog^{(r)}<-0.08\}
=\frac{62}{2000}=0.031.
\]
This is an empirical bootstrap tail fraction, not a null-calibrated test $p$-value.
The ECE within-margin statements use pointwise $90\%$ percentile and BCa intervals
\citep{lakens2017equivalence,efron1987bootstrap}. The simultaneous maximum-contrast
horizon test answers the separate question of equivalence across lead times.

\paragraph{Metric and margin interpretation.}
Mean NLL is
$-\frac{1}{n}\sum_e[y_e\log p_e+(1-y_e)\log(1-p_e)]$.
Positive $\dlog$ means higher probability on realized outcomes.
The ECE margin is two percentage points of average bin discrepancy.
At $1$d, raw ECE is $0.014$, bounding even a perfect ECE correction below $0.02$.
Raw reliability is about $0.00020$, leaving little room for a reliability gain.
Near-calibration makes unnecessary fitting a poor deployment choice.

A $0.08$-nat loss equals $\log(0.65/0.60)\approx0.080$ and about $0.115$ bits.
It reduces geometric mean probability on outcomes by
$1-\exp(-0.08)\approx7.7\%$.
The observed within-horizon log-score SD is $0.31$--$0.42$ nats, making this roughly
a small standardized change. Under $2\mathrm{FN}+\mathrm{FP}$,
$0.02$ mean loss units equals one additional false negative per $100$ decisions,
or one additional false positive per $50$, with other outcomes unchanged.
It is not necessarily a decision-threshold change for an individual forecast.

\section{Results}

\subsection{Crowd calibration is venue-specific}

On the $633$-market balanced Polymarket panel, Friedman ($p=0.528$) and Page
($p=0.412$) tests detect no horizon effect. All simultaneous pairwise intervals
include zero. The largest contrast is $6$m minus $1$d, $+0.016$ ECE
(CI $\ci{-0.004}{+0.036}$): direct horizon equivalence fails at $\pm0.02$
($p=0.107$) and passes at $\pm0.04$ ($p=0.021$). We therefore report no detected
trend, not equivalence at the tighter margin.

\begin{table}[!ht]
\caption{Balanced-panel horizon audit. Trend $p$ is Page's test.}
\label{tab:venues}
\centering
\small
\begin{tabular}{lrrcl}
\toprule
Venue & Markets & ECE range & Trend $p$ & Max contrast $[95\%$ CI$]$\\
\midrule
Polymarket & $633$ & $.014$--$.030$ & $.412$ & $+.016\ \ci{-.004}{+.036}$\\
Metaculus & $389$ & $.019$--$.031$ & $.351$ & $+.012\ \ci{-.007}{+.032}$\\
Kalshi & $183$ & $.034$--$.148$ & $<.001$ & $+.114\ \ci{+.062}{+.173}$\\
\bottomrule
\end{tabular}
\end{table}

Recalibration itself falls within $\pm0.02$ ECE of a no-op at every horizon:
all pointwise $90\%$ intervals lie within the margin, including the BCa checks
(Table~\ref{tab:crowd-intervals}).
At $1$d, decision loss worsens by $0.007$ (CI $\ci{-0.013}{-0.001}$), within
the chosen tolerance. Excluded short-lived markets have similar near-term ECE;
panel composition and estimator checks appear in Appendix~\ref{sec:crowd}.

\subsection{The protocol detects and corrects persistent miscalibration}

Kalshi supplies the positive case. Reliability improves by $+0.0387$
(CI $\ci{+0.0198}{+0.0591}$) on $183$ retrospective markets and by $+0.0312$
(CI $\ci{+0.0094}{+0.0548}$) on $67$ later events. Both intervals exclude zero,
and utility checks pass: the protocol returns \textsc{recalibrate}
(Table~\ref{tab:controls}).

\begin{table}[!ht]
\caption{Kalshi: a persistent defect passes the temporal-holdout protocol.
All displayed CIs are $95\%$.}
\label{tab:controls}
\centering
\small
\begin{tabular}{lrccl}
\toprule
Evaluation & $n$ & $\drel$ $[95\%$ CI$]$ & $\dlog$ $[95\%$ CI$]$ & Decision\\
\midrule
Retrospective & $183$ & $+.0387\ \ci{+.0198}{+.0591}$ & $+.029\ \ci{-.018}{+.077}$ & candidate\\
Later events & $67$ & $+.0312\ \ci{+.0094}{+.0548}$ & $+.021\ \ci{-.031}{+.074}$ & recalibrate\\
\bottomrule
\end{tabular}
\end{table}

The stage-one decision-loss change is $-0.004$
(CI $\ci{-0.019}{+0.012}$), within the $0.02$ tolerance.
The correction passes the reliability screen, preserves utility, and carries its
gain into independent later events. This is a venue-level temporal-holdout result;
the model evaluation additionally requires frozen prospective confirmation.

\subsection{The protocol blocks gains that do not persist}

\begin{table}[!ht]
\caption{LLM ensemble reliability screen. Two pointwise intervals exclude zero,
but no tier passes Holm correction. Raw $p$ values test $\drel>0$;
effect intervals are pointwise $95\%$.}
\label{tab:holm}
\centering
\small
\begin{tabular}{lccc}
\toprule
Tier & $\drel$ $[95\%$ CI$]$ & Raw $p$ & Holm $p$\\
\midrule
Efficient & $+.0071\ \ci{+.0001}{+.0148}$ & $.0498$ & $.1494$\\
Balanced & $+.0057\ \ci{-.0008}{+.0128}$ & $.0742$ & $.1494$\\
Flagship & $+.0068\ \ci{+.0010}{+.0139}$ & $.0611$ & $.1494$\\
\bottomrule
\end{tabular}
\end{table}

The efficient ensemble has pointwise $\drel=+0.0071$
(CI $\ci{+0.0001}{+0.0148}$). Taken one at a time, efficient and flagship
intervals exclude zero. Across the three-tier family, none passes
(all adjusted $p=0.1494$). The smallest raw value, $0.0498$, exceeds the first
Holm threshold, $0.05/3$. The deployment screen returns \textsc{skip}.

Independent checks reinforce that decision:
\begin{itemize}
\item \textbf{Ensemble dependence.} Dropping Claude Haiku 4.5 removes the positive
efficient interval: $\drel=+0.0053$, CI $\ci{-0.0021}{+0.0132}$.
\item \textbf{Later events.} On $111$ events, efficient $\drel=-0.0097$
(CI $\ci{-0.0228}{+0.0078}$) and $\dlog=-0.093$
(CI $\ci{-0.151}{-0.036}$). Log-score deterioration is significant relative to zero,
and noninferiority fails.
\item \textbf{Frozen prospective evaluation.} On $312$ resolved outcomes, every tier's
reliability interval includes zero (Table~\ref{tab:prospective}).
\item \textbf{Smoother maps.} Platt and beta reduce the isotonic log-score penalty,
but neither establishes a reliability gain (Table~\ref{tab:recalibrators}).
\end{itemize}

The efficient retrospective gain is concentrated at $1$d--$1$m, not $3$m--$6$m
($+0.0114$ versus $+0.0009$; interaction $p=0.021$).
Its log-score bootstrap tail fraction is $62/2000=0.031$
(Section~\ref{sec:inference}). Individual-model and leave-one-out estimates
appear in Appendix~\ref{sec:models}.
This dependence motivates checking the ensemble rather than treating additional
models as independent confirmations, a distinction also central to common-mode
verification audits \citep{agrawal2026threeverifiers}.

\begin{table}[H]
\caption{Smoother maps reduce score penalties but do not rescue deployment.
Efficient ensemble, $318$ retrospective markets.}
\label{tab:recalibrators}
\centering
\small
\begin{tabular}{lcc}
\toprule
Recalibrator & $\drel$ $[95\%$ CI$]$ & $\dlog$ $[90\%$ CI$]$\\
\midrule
Isotonic & $+.0071\ \ci{+.0001}{+.0148}$ & $-.021\ \ci{-.058}{+.015}$\\
Platt & $+.0034\ \ci{-.0028}{+.0099}$ & $-.008\ \ci{-.041}{+.025}$\\
Beta & $+.0048\ \ci{-.0014}{+.0113}$ & $-.012\ \ci{-.047}{+.022}$\\
\bottomrule
\end{tabular}
\end{table}

\begin{figure}[!ht]
\centering
\includegraphics[width=\linewidth]{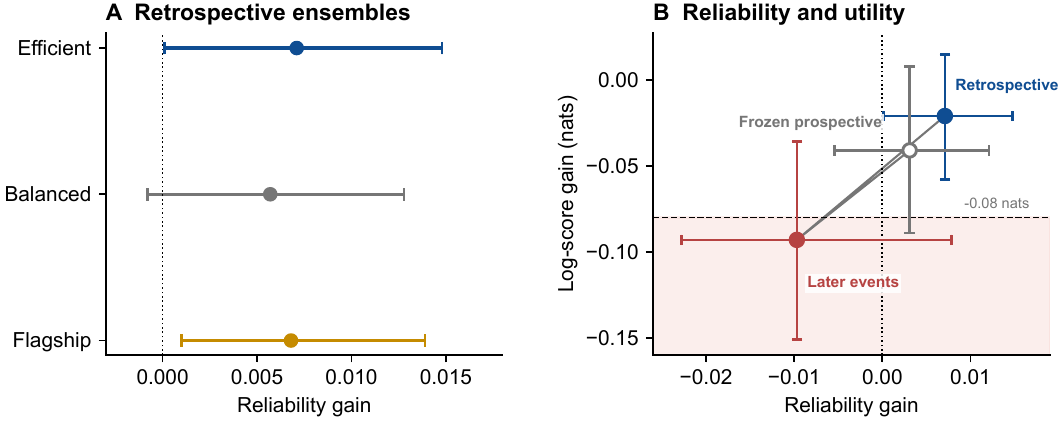}
\caption{The protocol blocks a correction that looks positive in hindsight.
\textbf{A:} Pointwise $95\%$ reliability CIs; no tier passes the familywise test.
\textbf{B:} The efficient ensemble across evaluations. Reliability CIs are $95\%$;
the retrospective log-score CI is $90\%$, and validation log-score CIs are $95\%$.
The dashed line marks the utility tolerance; deployment also requires reliability
and temporal confirmation.}
\label{fig:decision-path}
\end{figure}

A rule that deployed the efficient map solely because its retrospective pointwise
interval excludes zero would have approved a correction with a measured
$0.093$-nat score loss on later events. This is the deployment failure the protocol
prevents. The later reliability estimate changes sign, but its interval includes
zero and the retrospective estimate; the significant deterioration is in log score.

Frozen prospective efficient reliability is $+0.0031$
(CI $\ci{-0.0054}{+0.0121}$), returning \textsc{skip}. Reliability takes precedence:
the utility interval $\ci{-0.089}{+0.008}$ does not turn an unresolved gain into
\textsc{reject}. The decision holds across maturity, cohort, and pending-outcome
checks (Appendix~\ref{sec:prospective}).

\begin{table}[!ht]
\caption{Frozen prospective results on $312$ resolved markets.
Every reliability interval includes zero, yielding \textsc{skip}.}
\label{tab:prospective}
\centering
\small
\begin{tabular}{lcc}
\toprule
Forecast set & $\drel$ $[95\%$ CI$]$ & $\dlog$ $[95\%$ CI$]$\\
\midrule
Efficient & $+.0031\ \ci{-.0054}{+.0121}$ & $-.041\ \ci{-.089}{+.008}$\\
Balanced & $+.0018\ \ci{-.0067}{+.0108}$ & $-.053\ \ci{-.107}{+.003}$\\
Flagship & $+.0024\ \ci{-.0061}{+.0115}$ & $-.048\ \ci{-.102}{+.007}$\\
Anchor & $+.0019\ \ci{-.0072}{+.0117}$ & --\\
Crowd & $-.0005\ \ci{-.0039}{+.0030}$ & --\\
\bottomrule
\end{tabular}
\end{table}

\section{Operating characteristics}
\label{sec:controls}

The Kalshi result establishes a positive temporal-validation path.
Synthetic controls quantify how often the full procedure detects an injected
defect at the sample sizes used in the model experiment.

\paragraph{Synthetic control.}
We inject the known logistic distortion
$f(p)=\operatorname{logistic}(0.15+0.85\operatorname{logit}(p))$.
At $318$ events, the stage-one reliability gain is $+0.0243$
(CI $\ci{+0.0121}{+0.0379}$). With $300$ simulated prospective events, the full
two-stage procedure returns \textsc{recalibrate} in $94.2\%$ of $1{,}000$ runs.
At the actual prospective size of $312$, its detection rate is $91.7\%$.
For a smaller effect of $+0.007$, detection is $23.4\%$.
The contrast is sharp: high detection for the injected larger defect, low
detection for the small effect that matches the retrospective model signal.

\begin{figure}[!ht]
\centering
\includegraphics[width=\linewidth]{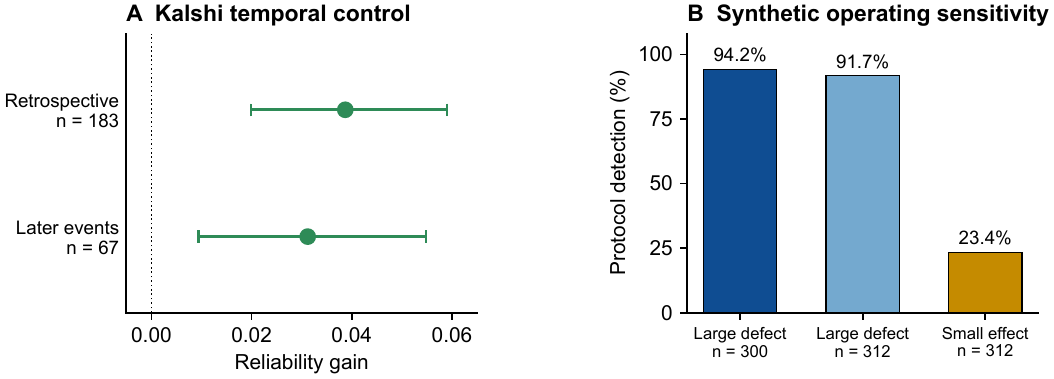}
\caption{Positive controls distinguish persistent defects from small unresolved
effects. \textbf{A:} Kalshi reliability gains with $95\%$ CIs remain positive on
later events. \textbf{B:} Full-protocol detection rates for the synthetic logistic
distortion and a smaller $+0.007$ effect; $n$ is the simulated validation size.
Percentages are operating characteristics of the evaluated simulation settings.}
\label{fig:controls}
\end{figure}

\begin{table}[H]
\caption{Power diagnostics. Detection thresholds target $80\%$ power for the
stated endpoint; simulation rates concern the full two-stage procedure.}
\label{tab:power}
\centering
\small
\begin{tabular}{lrl}
\toprule
Setting & Markets & Diagnostic\\
\midrule
Later-event reliability & $111$ & minimum effect about $0.015$\\
Prospective reliability & $312$ & minimum effect about $0.010$\\
Later-event log score & $111$ & minimum effect about $0.052$ nats\\
Synthetic larger defect & $300$ prospective & $94.2\%$ detection\\
Synthetic larger defect & $312$ prospective & $91.7\%$ detection\\
Synthetic small effect ($+0.007$) & $312$ prospective & $23.4\%$ detection\\
\bottomrule
\end{tabular}
\end{table}

At $312$ validation events, the protocol detects the injected larger defect in
$91.7\%$ of runs but the small $+0.007$ effect in only $23.4\%$.
The retrospective model signal is below the $80\%$-power reliability thresholds
of $0.015$ at $111$ markets and $0.010$ at $312$ markets.
In contrast, the measured later-event score loss of $0.093$ nats exceeds the
$0.052$-nat log-score detection threshold, and its $95\%$ interval excludes zero.
Score deterioration is established; deterioration beyond the $0.08$ tolerance is
not, because the interval straddles that margin.
Log-score tolerances from $0.04$ to $0.16$ nats do not change the model deployment
decision: reliability and temporal confirmation still fail.

\section{Discussion}

\paragraph{Selective, not negative.}
The same protocol recalibrates Kalshi, leaves Polymarket and Metaculus alone,
and blocks LLM maps that look positive in hindsight.
An audit that always or never recommends correction cannot discriminate between
these cases. This one gives different answers when the evidence differs.
The contribution is a deployment decision, not a blanket verdict on recalibration.

\paragraph{Why both endpoints.}
A flexible map can shrink binned reliability error while assigning very low
probability to realized outcomes. Kalshi combines persistent reliability gain
with passing utility checks. The model ensembles do not establish a temporal
reliability gain, and the efficient map incurs a significant later log-score loss.
Platt and beta reduce the retrospective score penalty but do not rescue the
deployment case. Better behavior on one metric does not waive the other gates.
The same distinction motivates audited reward drafting
\citep{agrawal2026turbogrpo} and transaction-level checks in coding agents
\citep{agrawal2026actionproof}: a useful intermediate signal must still satisfy
the acceptance conditions of the system that uses it.

\paragraph{Relevance to temporal foundation models.}
Post-hoc calibration creates an additional deployment decision for a foundation
forecaster. The reliability horizon is a portable gate for that step.
Balanced comparison controls composition, cross-fitting limits optimism,
leave-one-out exposes ensemble dependence, and frozen evaluation tests persistence.
Together, these checks distinguish an attractive historical correction from one
that deserves deployment.
The principle applies beyond the specific isotonic, Platt, and beta maps tested
here. Uncertainty-aware calibrators and evidence-level forecasting methods
\citep{dai2026bbc,liu2026chain} can also be assessed with temporal and utility
gates, although neither method is evaluated in this study.

\paragraph{Temporal context is not temporal benefit.}
Operational incident retrieval, continual repair memory, and temporal-validity
memory evaluation study different ways of carrying information across time
\citep{agrawal2026incident,agrawal2026proofdebt,agrawal2026temporalvalidity}.
They motivate a useful separation: retaining or filtering historical information
is one design choice; showing that it improves the next decision is another.
The reliability horizon makes that second question explicit for recalibration.
Self-healing orchestrators likewise place recovery inside a bounded runtime
procedure \citep{babu2026selfhealing}; a forecast correction needs its own
acceptance rule rather than inheriting approval from the surrounding agent.

\paragraph{Match the audit to the failure.}
Forecasting applications span economic time series
\citep{agrawal2018arima,soni2026viability} and environmental forecasts
\citep{kurki2025precipitation,murphy2025metocean}; related damage-assessment
systems use pre- and post-event imagery \citep{feng2026dddas}.
The appropriate evidence depends on the failure being tested. Matched-access
interventional tests isolate procedure \citep{agrawal2026procedure}; prosodic
contrast sets test information absent from transcript-only judgments
\citep{agrawal2026textjudges}; formal-specification studies distinguish
failure modes and preserve witnesses before repair
\citep{agrawal2026counterexamples,agrawal2026correctness}.
Our audit fixes event composition and freezes predictions because its target is
a correction's persistence, not the forecaster's reasoning or general competence.

\paragraph{Limitations.}
Balanced-panel selection favors long-lived markets. Six-month prospective outcomes
are sparse ($8$ of $21$ resolved). As-of-date retrieval excludes future documents,
not knowledge in model weights; frozen prediction removes post-resolution querying.
Tolerances are operational and application-specific, and small reliability effects
remain below the available panels' detection thresholds.
Margin and maturity sensitivities preserve the deployment decision.

\paragraph{Takeaway.}
Do not deploy a recalibration map because its retrospective calibration metric
improves. Require the gain to survive multiplicity, utility, and independent time.
The Kalshi correction passes that test; the evaluated LLM corrections do not.

\section{Reproducibility}

The reproducibility package contains a pinned Python environment, deterministic
analysis scripts, per-row temporal-validity decisions, prospective registration
and freeze timestamps, cached snapshots for all three venues, inference settings
and prompts, and machine-readable table and figure values.
All analyses regenerate without new model API calls; the package has been checked
in a clean environment. The ensemble estimand, cross-fitting, market-level bootstrap,
interval levels, and decision precedence are specified above.
Replayable dated environments \citep{ye2026forecastdojo} and commitment-based
forecast registries \citep{nechepurenko2026foresight} offer complementary ways to
separate reproducible historical evaluation from predictions fixed before outcomes.

\begingroup
\small
\setlength{\bibsep}{4pt}
\bibliographystyle{unsrtnat}
\bibliography{references}
\endgroup

\clearpage
\appendix
\setlength{\intextsep}{10pt plus 2pt minus 2pt}

\section{Crowd robustness and panel selection}
\label{sec:crowd}

\begin{table}[H]
\caption{Raw-minus-recalibrated ECE. Both interval constructions are pointwise
$90\%$; the last column is an empirical bootstrap tail diagnostic, not a
null-calibrated TOST $p$-value.}
\label{tab:crowd-intervals}
\centering
\small
\begin{tabular}{lcccc}
\toprule
Horizon & $\Delta$ECE & Percentile CI & BCa CI & Tail fraction\\
\midrule
$1$d & $-.00913$ & $\ci{-.01983}{+.00187}$ & $\ci{-.0183}{+.0020}$ & $.018$\\
$1$w & $-.00041$ & $\ci{-.01372}{+.00842}$ & $\ci{-.0131}{+.0079}$ & $.004$\\
$1$m & $-.00582$ & $\ci{-.01961}{+.00539}$ & $\ci{-.0189}{+.0048}$ & $.012$\\
$3$m & $-.00471$ & $\ci{-.01488}{+.00673}$ & $\ci{-.0142}{+.0061}$ & $.005$\\
$6$m & $+.00387$ & $\ci{-.01274}{+.01602}$ & $\ci{-.0119}{+.0153}$ & $.003$\\
\bottomrule
\end{tabular}
\end{table}

At $1$d the bootstrap distribution has skewness $-0.31$.
BCa adjustment changes the percentile endpoints without changing the within-margin
conclusion. A quantile near a margin does not, by itself, establish the calibration
of a tail-based test. Raw-minus-recalibrated ECE equivalence and cross-horizon
equivalence answer different questions.

\begin{table}[H]
\caption{Direct maximum-contrast horizon equivalence. The simultaneous upper
bound is $0.036$ ECE.}
\label{tab:horizon-equivalence}
\centering
\small
\begin{tabular}{lcl}
\toprule
ECE margin & TOST $p$ & Horizon-equivalence conclusion\\
\midrule
$0.01$ & -- & not established\\
$0.02$ & $0.107$ & not established\\
$0.03$ & $0.064$ & not established\\
$0.04$ & $0.021$ & established\\
\bottomrule
\end{tabular}
\end{table}

Balanced markets are longer-lived and more actively traded, with fewer
crypto/finance markets. Excluded short-lived markets have ECE $0.017$ at $1$d and
$0.024$ at $1$m. The available-horizon full-sample sensitivity also detects no
trend ($p=0.471$). This is corroborative evidence, not the same repeated-market
estimand as the balanced test. Selection still limits extrapolation to newly
created or short-lived markets.

\begin{table}[H]
\caption{Estimator sensitivity on the balanced Polymarket panel.}
\label{tab:ece-sensitivity}
\centering
\small
\begin{tabular}{lccc}
\toprule
Estimator & ECE range & Friedman $p$ & Pattern changes?\\
\midrule
Equal-width, 10 bins & $.014$--$.030$ & $.528$ & --\\
Equal-width, 15 bins & $.016$--$.032$ & $.493$ & no\\
Equal-mass, 10 bins & $.012$--$.027$ & $.541$ & no\\
Debiased ECE \citep{kumar2019verified} & $.011$--$.026$ & $.562$ & no\\
Kernel estimate & $.015$--$.031$ & $.517$ & no\\
\bottomrule
\end{tabular}
\end{table}

\begin{table}[H]
\caption{Cross-venue ECE on each balanced panel.}
\label{tab:venue-detail}
\centering
\small
\begin{tabular}{lccccc}
\toprule
Venue & $1$d & $1$w & $1$m & $3$m & $6$m\\
\midrule
Polymarket & $.014$ & $.021$ & $.026$ & $.023$ & $.030$\\
Metaculus & $.021$ & $.019$ & $.025$ & $.028$ & $.031$\\
Kalshi & $.034$ & $.041$ & $.058$ & $.092$ & $.148$\\
\bottomrule
\end{tabular}
\end{table}

\section{Ensemble heterogeneity and recalibrator choice}
\label{sec:models}

We display raw tests and percentile intervals separately; pointwise interval
exclusion is not familywise significance. Efficient consists of GPT-5.6 Luna,
Claude Haiku 4.5, and Nova 2 Lite;
balanced consists of GPT-5.6 Terra, Claude Sonnet 5, and Nova Premier;
flagship consists of GPT-5.6 Sol, Claude Opus 5, and gpt-oss-120b.
The last is additionally scored as the open-weight anchor, not as a tenth model.
Intervals characterize these evaluated ensembles, not a population of capability
classes.

\begin{table}[H]
\caption{Cross-fitted individual-model estimates. These diagnostic intervals do
not replace the primary ensemble-family tests.}
\label{tab:model-level}
\centering
\footnotesize
\begin{tabular}{llcc}
\toprule
Model & Tier & $\drel$ $[95\%$ CI$]$ & $\dlog$ $[90\%$ CI$]$\\
\midrule
GPT-5.6 Luna & Efficient & $+.0042\ \ci{-.0031}{+.0119}$ & $-.021\ \ci{-.058}{+.015}$\\
Claude Haiku 4.5 & Efficient & $+.0108\ \ci{+.0029}{+.0194}$ & $-.038\ \ci{-.081}{+.004}$\\
Nova 2 Lite & Efficient & $+.0063\ \ci{-.0018}{+.0149}$ & $-.036\ \ci{-.079}{+.007}$\\
GPT-5.6 Terra & Balanced & $+.0039\ \ci{-.0036}{+.0118}$ & $-.047\ \ci{-.092}{+.001}$\\
Claude Sonnet 5 & Balanced & $+.0024\ \ci{-.0051}{+.0103}$ & $-.032\ \ci{-.074}{+.010}$\\
Nova Premier & Balanced & $+.0109\ \ci{+.0021}{+.0203}$ & $-.056\ \ci{-.107}{-.008}$\\
GPT-5.6 Sol & Flagship & $+.0051\ \ci{-.0024}{+.0131}$ & $-.078\ \ci{-.129}{-.031}$\\
Claude Opus 5 & Flagship & $+.0086\ \ci{+.0013}{+.0167}$ & $-.084\ \ci{-.138}{-.034}$\\
gpt-oss-120b & Flagship/anchor & $+.0073\ \ci{-.0009}{+.0162}$ & $-.044\ \ci{-.091}{+.004}$\\
\bottomrule
\end{tabular}
\end{table}

\begin{table}[H]
\caption{Efficient-ensemble leave-one-model-out sensitivity.}
\label{tab:lomo}
\centering
\small
\begin{tabular}{lcc}
\toprule
Dropped model & $\drel$ $[95\%$ CI$]$ & Pointwise CI above zero?\\
\midrule
None & $+.0071\ \ci{+.0001}{+.0148}$ & yes\\
GPT-5.6 Luna & $+.0086\ \ci{+.0012}{+.0167}$ & yes\\
Claude Haiku 4.5 & $+.0053\ \ci{-.0021}{+.0132}$ & no\\
Nova 2 Lite & $+.0075\ \ci{+.0002}{+.0155}$ & yes\\
\bottomrule
\end{tabular}
\end{table}

Platt and beta reduce the log-score penalty, consistent with smoother corrections,
but also reduce the estimated reliability gain. Clipped versus unclipped isotonic
maps differ by about $0.006$--$0.009$ nats at horizons where more than $12\%$ of
forecasts have $p<0.02$ or $p>0.98$. The clipping-related change accounts for
$31\%$ of the total log-score penalty at $1$d and $18\%$ at $6$m.
This comparison describes the fitted maps; it does not establish that clipping
alone causes the temporal result.

\section{Temporal validation and prospective robustness}
\label{sec:prospective}

\begin{table}[H]
\caption{Later-event evaluation ($111$ markets). Every reliability interval
crosses zero, so all set-specific decisions are \textsc{skip}.
Every log-score lower bound is below $-0.08$ nats.}
\label{tab:later-all}
\centering
\small
\begin{tabular}{lcc}
\toprule
Forecast set & $\drel$ $[95\%$ CI$]$ & $\dlog$ $[95\%$ CI$]$\\
\midrule
Efficient & $-.0097\ \ci{-.0228}{+.0078}$ & $-.093\ \ci{-.151}{-.036}$\\
Balanced & $-.0019\ \ci{-.0147}{+.0128}$ & $-.068\ \ci{-.128}{+.006}$\\
Flagship & $+.0022\ \ci{-.0121}{+.0187}$ & $-.069\ \ci{-.139}{+.009}$\\
Anchor & $-.0068\ \ci{-.0201}{+.0089}$ & $-.071\ \ci{-.133}{+.002}$\\
\bottomrule
\end{tabular}
\end{table}

Efficient's later log-score interval is wholly negative, establishing score
deterioration relative to zero, but straddles $-0.08$: failure of noninferiority
does not establish deterioration greater than that tolerance.
The reliability CI contains the retrospective estimate; neither a significant
reliability reversal nor zero true benefit follows from the point-estimate sign.

\begin{table}[H]
\caption{Prospective efficient-ensemble sensitivity. All intervals cross zero.}
\label{tab:prospective-robustness}
\centering
\small
\begin{tabular}{lrc}
\toprule
Analysis & Resolved $n$ & $\drel$ $[95\%$ CI$]$\\
\midrule
All observed & $312$ & $+.0031\ \ci{-.0054}{+.0121}$\\
Mature short horizons & $189$ & $+.0048\ \ci{-.0029}{+.0132}$\\
Long horizons only & $123$ & $+.0011\ \ci{-.0089}{+.0118}$\\
Original cohort & $198$ & $+.0027\ \ci{-.0069}{+.0131}$\\
Extension cohort & $114$ & $+.0038\ \ci{-.0071}{+.0156}$\\
\bottomrule
\end{tabular}
\end{table}

\begin{table}[H]
\caption{Bounds assigning all $74$ pending outcomes in the direction least or
most favorable to recalibration. Each decision remains \textsc{skip}.}
\label{tab:pending-bounds}
\centering
\small
\begin{tabular}{lc}
\toprule
Pending-outcome scenario & Efficient $\drel$ $[95\%$ CI$]$\\
\midrule
Raw favored & $+.0009\ \ci{-.0074}{+.0097}$\\
Observed only & $+.0031\ \ci{-.0054}{+.0121}$\\
Recalibration favored & $+.0057\ \ci{-.0028}{+.0148}$\\
\bottomrule
\end{tabular}
\end{table}

\begin{table}[H]
\caption{Prospective registry maturity at the September 15, 2026 analysis.}
\label{tab:prospective-status}
\centering
\small
\begin{tabular}{lrrrr}
\toprule
Horizon & Registered & Resolved & Pending & Censored\\
\midrule
$1$d & $33$ & $33$ & $0$ & $0$\\
$1$w & $63$ & $62$ & $1$ & $0$\\
$1$m & $99$ & $94$ & $4$ & $1$\\
$3$m & $158$ & $112$ & $43$ & $3$\\
$6$m & $21$ & $8$ & $13$ & $0$\\
$>6$m & $16$ & $3$ & $13$ & $0$\\
\midrule
Total & $390$ & $312$ & $74$ & $4$\\
\bottomrule
\end{tabular}
\end{table}

The $123$ resolved long-horizon markets comprise $112$ at $3$m, $8$ at $6$m,
and $3$ beyond $6$m. Thus most long-horizon evidence is three-month evidence;
the pending-outcome checks do not make six-month coverage mature.

\end{document}